\documentclass[11pt,a4paper]{article}
\usepackage[utf8]{inputenc}
\usepackage[T1]{fontenc}
\usepackage[margin=2.5cm]{geometry}
\usepackage{graphicx}
\usepackage{amssymb}
\usepackage[colorlinks=true,allcolors=blue]{hyperref}
\newcommand{\orcid}[1]{\href{https://orcid.org/#1}{\includegraphics[width=8pt]{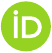}}}

\newcommand{\ack}[1]{\section*{Acknowledgments}#1}
\newcommand{\funding}[1]{\section*{Funding}#1}
\newcommand{\data}[1]{\section*{Data availability}#1}

\usepackage{xcolor}
\usepackage{dashrule}
\definecolor{verdes}{RGB}{0, 128, 0}
\definecolor{celeste}{RGB}{0,191,191}
\definecolor{rosa}{RGB}{191, 0, 191}
\usepackage{float}
\usepackage{amsmath}
\usepackage{tabularx}
\usepackage{ragged2e}
\usepackage{placeins}
\providecommand{\lt}{<}

\begin{document}

\title{Enhancing Sensitivity of Optical Refractive Index Sensors Using Uniaxial Crystals}

\date{}
\maketitle
\vspace{-2em}
\begin{center}
German E. Caro$^{1,2,*}$\orcid{0009-0003-3003-7525}, Francisco E. Veiras$^{1}$, Liliana I. Perez$^{1}$ and Eduardo O. Acosta$^{1}$

\medskip
\begin{minipage}{0.92\linewidth}\centering
{\small $^1$Universidad de Buenos Aires, Facultad de Ingeniería, Grupo de Láser, Óptica de Materiales y Aplicaciones Electromagnéticas, Paseo Colón 850, 1063 Buenos Aires, Argentina}

{\small $^2$CONICET, Buenos Aires, Argentina}

{\small $^*$Author to whom any correspondence should be addressed.}

{\small E-mail: gcaro@fi.uba.ar}
\end{minipage}
\end{center}

\begin{abstract}
  Optical refractive index sensors are widely used in fields such as biomedical diagnostics, environmental monitoring, and industrial process control. These sensors often rely on reflectivity measurements at isotropic dielectric interfaces, but their performance can be limited in applications requiring high sensitivity or differential measurements. This study explores one of the principal planes of uniaxial crystals to enhance the performance of optical sensors by leveraging their birefringent properties, which introduce polarization-dependent reflection coefficients. Analytical expressions for reflection coefficients and total reflection critical angles were deduced for ordinary and extraordinary modes, and numerical analysis was performed to analyze the sensitivity as a function of the angle of incidence and the refractive index. Results demonstrate that uniaxial crystals, such as calcite, exhibit significant advantages over isotropic materials, including improved noise reduction through differential sensing. This work establishes a theoretical framework for developing highly sensitive and versatile optical sensors based on uniaxial-isotropic interfaces.
\end{abstract}


\section{Introduction}

%Dynamical optical sensors, such as those based on the reflectivity of optical beams on interfaces between two media, can be useful for measuring small changes in the refractive index of fluid media. These changes can be a product of the propagation of ultrasonic waves. Previous research on isotropic-dielectric interfaces has  numerically, analytically, and experimentally shown the capabilities of such sensors. If instead the solid medium is made of a uniaxial crystal, new particularities emerge. In these interfaces, the reflected beam has a different direction and phase velocity depending on the mode, either s or p. Also, as is known for isotropic interfaces, the sensitivity of these kind of sensors is greater near the critical angle of total internal reflection, which is different on uniaxial media for each mode. This allows us to use a differential method of sensing between both modes with greater sensitivity than in isotropic interfaces.

Optical refractive index sensors play a crucial role in various fields, including biomedical diagnostics \cite{das2023surface}, environmental monitoring, and industrial process control. These sensors detect changes in the refractive index of a medium, which can be correlated with physical or chemical properties of interest \cite{zhu2017ultrasonic} \cite{chen2018situ}. Among the various sensing techniques, those based on reflectivity measurements at dielectric interfaces have proved to be particularly effective due to their simplicity and sensitivity \cite{vallejo2021dielectric}. Traditional sensors of this type often employ interfaces between isotropic dielectrics. However, the performance of these sensors can be limited, particularly when high sensitivity or differential measurements are required.

In addition to these reflectivity-based methods, various alternative optical sensing approaches have been explored \cite{dong2016optical}, such as surface plasmon resonance spectroscopy \cite{araguillin2025detailed} \cite{chaudhary2025optically}, lossy mode resonance refractometers \cite{sharma2024compact}, optofluidic devices using partial reflection \cite{zhang2017optofluidic}, and interferometric techniques based on total internal reflection for real-time refractive index mapping \cite{zhou2018dynamic}. Recent efforts also include the development of standardized sensitivity metrics for better comparison between sensor types \cite{efimov2024determination}.

This work investigates the potential of using anisotropic materials, specifically uniaxial crystals, to enhance the performance of optical refractive index sensors. Uniaxial crystals, characterized by their birefringent nature, exhibit different refractive indices for ordinary and extraordinary polarized light. This anisotropy introduces new characteristics at the interface with an isotropic medium, leading to polarization-dependent reflection coefficients. By exploiting this polarization dependence, a differential sensing approach can be implemented, offering potential advantages in sensitivity and signal-to-noise ratio compared to single-mode detection in isotropic interfaces. Furthermore, the critical angle for total internal reflection differs for each polarization mode, providing additional degrees of freedom in sensor design and optimization.

%Here, we present a detailed theoretical analysis of the reflectivity at a uniaxial-isotropic interface. We use analytical expressions for the reflection coefficients and the critical angles for both ordinary and extraordinary modes. We then perform a comprehensive sensitivity analysis to investigate the optimal conditions for maximizing sensor performance, exploring the influence of crystal orientation, refractive index contrast, and angle of incidence. Finally, we discuss the practical implications of our findings and highlight potential applications of this sensing approach in areas such as [mention specific applications, e.g., ultrasound detection in medical imaging, real-time monitoring of chemical reactions]. This study aims to establish a foundation for the design and development of highly sensitive and versatile optical sensors based on the unique optical properties of uniaxial crystals.

While conventional sensors using isotropic materials provide adequate performance for many applications, their limitations in sensitivity and noise rejection present challenges in high-stakes environments, such as biomedical imaging or chemical reaction monitoring. This study addresses these gaps by introducing uniaxial crystals as a viable alternative.

In section~\ref{sec:theory} we present the analytical results needed to understand the reflection of plane waves in uniaxial-isotropic interfaces. With this we propose an experimental setup as an example of application in section~\ref{sec:example}. For our proposed setup, we study its sensitivity in section~\ref{sec:sens} for both partial reflection (section~\ref{sec:partial}) and total internal reflection (section~\ref{sec:total}) and analyze the setup with this study in section~\ref{sec:analysis}. Finally, we conclude the article with our conclusions.
\section{Theoretical Background}\label{sec:theory}

\begin{figure}[H]
  \centering
      \includegraphics[width=0.7\linewidth]{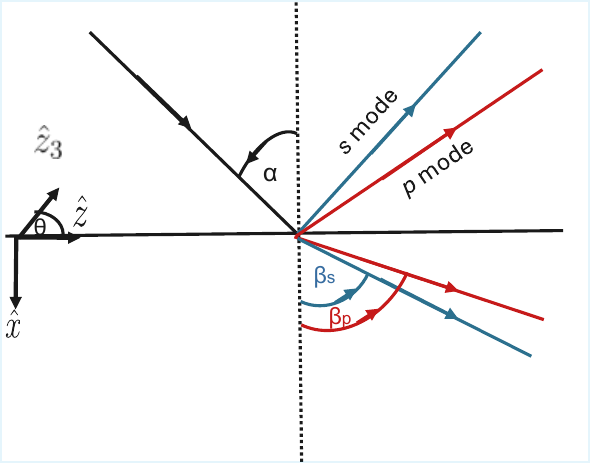}
  \caption{Geometry of the uniaxial–isotropic interface, showing the incident beam at angle $\alpha$, the reflected ordinary (blue) and extraordinary (red) rays, the transmitted ray in the isotropic medium at angle $\beta$, and the optical axis $\hat{z}_3$ oriented at an angle $\theta$ with respect to the surface normal.}
  \label{fig:fig1}
  \end{figure}

% Version 2
We consider a monochromatic plane wave of known amplitude and polarization impinging at an angle $\alpha$ on the interface between a uniaxial crystal, with $n_o$ and $n_e$ as the principal ordinary and extraordinary refractive indices respectively, and an isotropic medium of refractive index $n$ (Fig. \ref{fig:fig1}). Here, we analyze the case where the optical axis of the uniaxial crystal lies within the plane of incidence. For this geometry, if the incident wave has s-polarization, there will only be one reflected wave with s-polarization whose angle of reflection equals the angle of incidence, and only one transmitted wave with s-polarization whose angle with respect to the normal is $\beta_o$. If the incident wave drawn in the figure has p-polarization, the reflected wave will also have p-polarization but will not form the angle $\alpha$. In Fig. 1, it is considered that the incident wave contains both s and p polarizations; as a consequence, two reflected waves will appear, one with p-polarization and another with s-polarization, which are not superimposed.

Due to the anisotropy of the uniaxial crystal, the reflected beam exhibits distinct characteristics depending on the polarization mode, either s or p \cite{lekner2016theory}. The reflection coefficients for each mode are functions of $n_o$, $n_e$, $n$, $\alpha$, and the direction of the optical axis $\hat{z}_3$. These coefficients were calculated in \cite{caro2021influence} in terms of the wave number, and here they are expressed as a function of the angle between the wave vector and the normal to the interface.

\begin{equation}\label{eq:refo}
  r_o = \frac{n_o\cos\alpha_o-\sqrt{n^2-n_o^2\sin^2\alpha_o}}{n_o\cos\alpha_o+\sqrt{n^2-n_o^2\sin^2\alpha_o}}
\end{equation}
$r_o$ is the reflection coefficient for the ordinary mode, where $\alpha_o$ is the incident angle in the uniaxial-isotropic interface. For the extraordinary mode, the reflection coefficient is easier to understand and compare with the isotropic case if we write it in terms of the angle of the transmitted wave $\beta_e$, as given by \ref{eq:betaet}.

\begin{equation}\label{eq:refe}
%  r_e = \frac{\sqrt{\epsilon_o \epsilon_e} k_x - \epsilon \sqrt{\mu \omega^2 h_x - k_z^2}}{\sqrt{\epsilon_o \epsilon_e} k_x + \epsilon \sqrt{\mu \omega^2 h_x - k_z^2}}
  r_e = \frac{n_o n_e \cos\beta_e-n\sqrt{h_x-n^2\sin^2\beta_e}}{n_o n_e \cos\beta_e+n\sqrt{h_x-n^2\sin^2\beta_e}}
\end{equation}  

The auxiliary parameter $h_x$ is characteristic of the uniaxial crystal depending on the indices of refraction and the optical axis \cite{simon2007waves}

\begin{equation}\label{eq:hx}
  h_{x}=n_{o}^{2}\left(\hat{z}_{3}.\hat{z}\right)^{2}+n_{e}^{2}\left(\hat{z}_{3}.\hat{x}\right)^{2}
\end{equation}

From Eqs. (\ref{eq:refo}) and (\ref{eq:refe}), there are two angles of total reflection $\alpha_{Co}$ and $\alpha_{Ce}$, for the ordinary and extraordinary modes respectively.

\begin{equation}\label{eq:aco}
  \sin \alpha_{Co} = \frac{n}{n_o}  
\end{equation}
% CAMBIAR A ALPHAT PORQUE HAY VARIOS CRITICAS
%\begin{equation}\label{eq:ace}
  %\tan\frac{\alpha_{Ce}}{2}=\sqrt{1+\frac{\left(h_{xz}n-n_{e}n_{o}\sqrt{h_{x}-n^{2}}\right)^{2}}{h_{x}^{2}n^{2}}}+\frac{h_{xz}}{h_{x}}-\frac{n_{e}n_{o}\sqrt{h_{x}-n^{2}}}{h_{x}n}  
%\end{equation}

\begin{equation}\label{eq:ace}
\cot{\alpha_{Ce}}=\frac{n_{o}n_{e}\sqrt{h_{x}-n^2}-n h_{xz}}{n h_{x}}
\end{equation}

where the auxiliary parameter $h_{xz}$ is defined as \cite{simon2007waves}

\begin{equation}\label{eq:hxz}
   h_{xz}=(n_{e}^{2}-n_{o}^{2})\left(\hat{z}_{3}.\hat{z}\right)\left(\hat{z}_{3}.\hat{x}\right)
\end{equation}

Eq. \ref{eq:ace} is a novel result that has been calculated for the dispersion relationship in uniaxial crystals (see Appendix). This expression is not straightforward because the extraordinary refraction index depends on $n_o$, $n_e$, the direction of the optical axis $\hat{z}_3$ and the direction of propagation.

At these critical angles, the beam is completely reflected with no transmission at that polarization. Contrary to the isotropic-isotropic interface, it is possible that a beam with either $s$ or $p$ polarization is partially transmitted but not the other, since the critical angles (Eqs. \ref{eq:aco} and \ref{eq:ace}) are different unless $n_o = n_e$.

For angles of incidence smaller than the respective critical angles, Eqs. (\ref{eq:refo}) and (\ref{eq:refe}) are real, with a value between $-1$ and $1$. Nevertheless, for angles greater than the respective critical angles, the coefficients are complex numbers with moduli $1$ and the phases are functions of $\alpha$, $n_o$, $n_e$, $n$, $\hat{z}_3$ and the polarization mode.

Total internal reflection occurs when the angle of incidence is greater than the respective critical angle and there is no transmitted field. Then, the phase of the reflection coefficients $\Phi_o$ and $\Phi_e$ are given by \cite{lekner2016theory} \cite{caro2021influence} 

\begin{equation}
  \tan\Phi_{o}=-\frac{2n_{o}\cos\alpha_o\sqrt{n_{o}^{2}\sin^{2}\alpha_o-n^{2}}}{n_{o}^{2}-n^{2}-2(n_{o}^{2}\sin^{2}\alpha_o-n_{o}^{2})}
\end{equation}

\begin{equation}
%  \tan(\Phi_e)=-\frac{2\sqrt{\epsilon_{o}\epsilon_{e}}k_{x}\epsilon\sqrt{k_{z}^{2}-\mu\omega^{2}h_{x}}}{\epsilon_{o}\epsilon_{e}k_{x}{{}^2}-\epsilon^{2}(k_{z}^{2}-\mu\omega^{2}h_{x})}
  \tan\Phi_e=-\frac{2n_o n_e n \cos\beta_e \sqrt{h_x-n^2\sin^2\beta_e}}{n_o^2 n_e^2 \cos\beta_e^{2}-n^2(h_x-n^2\sin^2\beta_e)}
\end{equation}

This differential behaviour of the interface for s and p components can be exploited to build sensors based on a uniaxial-isotropic interface.

\section{Example of application}\label{sec:example}

%In the proposed experimental setup (Fig. \ref{fig:laus}), we consider a normally incident beam on one of the faces of an anisotropic crystal. For simplicity, we assume that the transmitted beam is also perpendicular to this face, with both the wavefront and the energy direction coinciding. This condition requires that the optical axis be either parallel or perpendicular to the face. Here, we choose the optical axis to be parallel to the first face of the crystal, resulting in an incident angle at the second interface that is equal to the left angle of the prism, $\alpha = \theta$.

\begin{figure}[H]
  \centering
      \includegraphics[width=0.7\linewidth]{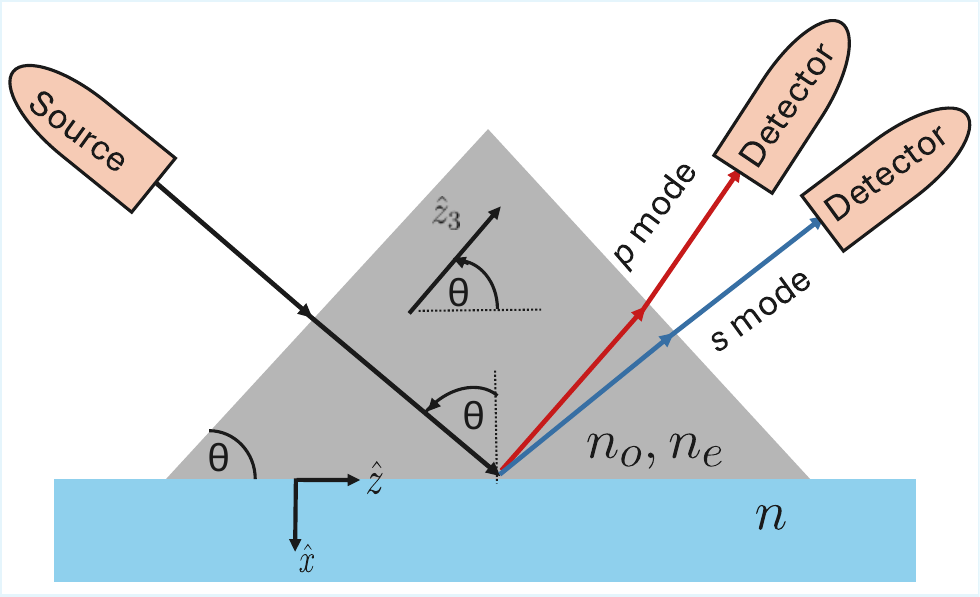}
  \caption{Schematic representation of the experimental setup with uniaxial crystal orientation.}
  \label{fig:laus}
  \end{figure}

In the proposed experimental setup (Fig. \ref{fig:laus}), we consider a normally incident beam on the input face of an anisotropic crystal. Therefore, the transmitted wavefront normals are also perpendicular to the input face. For ease of analysis, we also take a condition in which the wavefront and the energy direction is the same for both waves till they reach the sensing interface. This condition can be reached with the optical axis either parallel or perpendicular to the input face. Here, we choose the optical axis to be parallel to the first face of the crystal, resulting in an incident angle at the second interface that is equal to the left angle of the prism, and thus $\alpha_o=\alpha_e$. Note that there is a triple coincidence between the left angle of the prism, the angle of the optical axis, and the angle of the waves on the sensing interface. 

\begin{figure}
  \centering
      \includegraphics[width=0.7\linewidth]{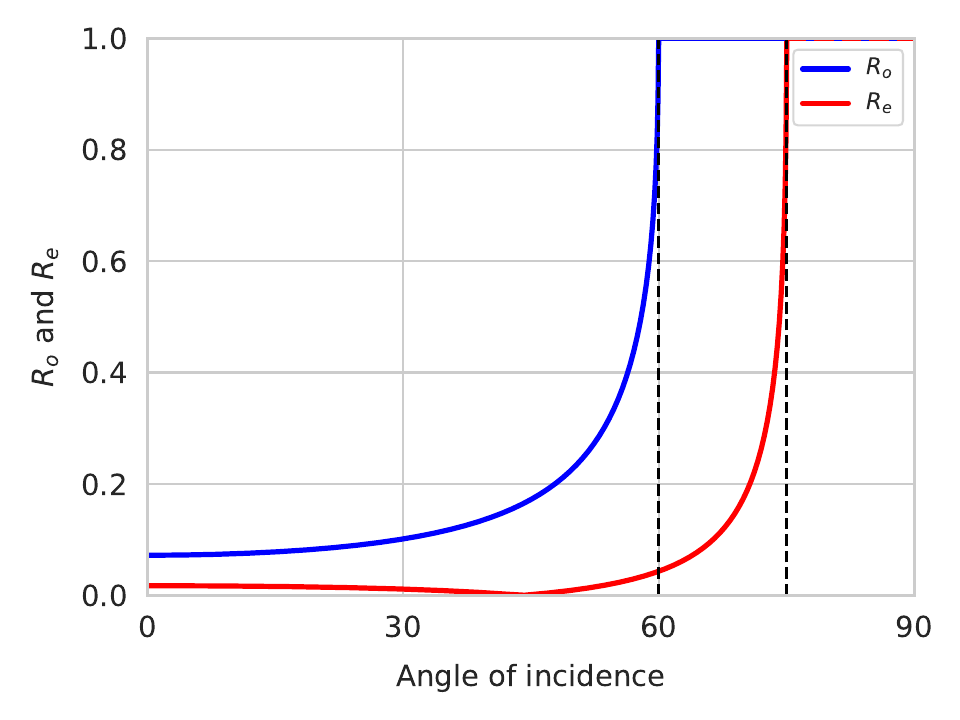}
      \includegraphics[width=0.7\linewidth]{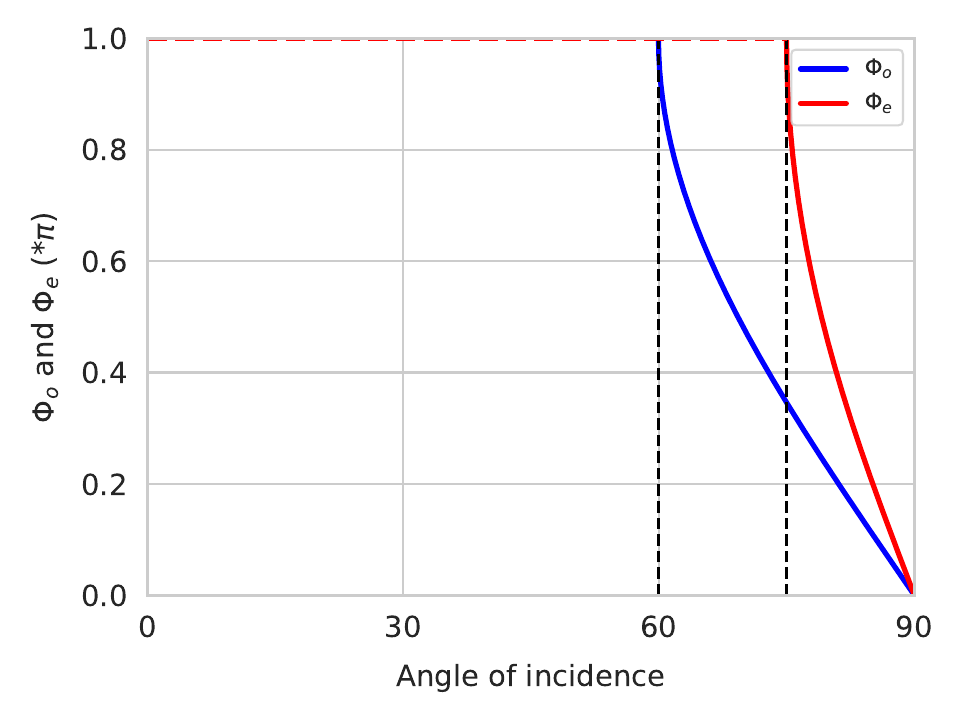}
  \caption{Diagram showing the moduli of the reflection coefficients for ordinary and extraordinary modes as a function of $\alpha$ on top and the phases on bottom.}
  \label{fig:rore}
  \end{figure}

%Fig. \ref{fig:rore}.a shows the moduli of the reflection coefficients for the ordinary and extraordinary modes as a function of $\alpha$. Calcite was chosen as the incident medium ($n_o=1.6584$, $n_e=1.4864$) and water $n=1.3330$ for the second medium (useful when dealing with medical applications, since it’s a value close to the one from biological tissue).
Fig. \ref{fig:rore}.a shows the moduli of the reflection coefficients for the ordinary and extraordinary modes as a function of theta. Note that every point in this Figure corresponds to a different prism (the left angle changes with theta). Calcite was chosen as the incident medium ($n_o = 1.6584$, $n_e = 1.4864$) and water $n = 1.3330$ for the second medium (useful when dealing with a wide range of biological applications).

%The phases of the Fresnel coefficients for the ordinary and extraordinary modes are drawn in Fig. \ref{fig:rore}. In both figures, the slope presents rapid changes for angles of incidence close to the critical angles ($\alpha_{co}=53.51^\circ$ and $\alpha_{ce}=62.73^\circ$).

The phases of the Fresnel coefficients for the ordinary and extraordinary modes versus theta are shown in Fig. \ref{fig:rore}. In both figures, the slope presents rapid changes for angles of incidence close to the critical angles ($\alpha_{co} = 53.51^{\circ}$ and $\alpha_{ce} = 62.73^{\circ}$ ).

% Fiin version 

% \begin{figure}
%   \centering
%       \includegraphics[width=1\linewidth]{figs/alphac_theta.pdf}
%   \caption{Ángulo crítico en función de $\theta$.}
%   \label{fig:alphactheta}
%   \end{figure}

% Version 2
The proposed sensor aims to dynamically detect small changes in the refractive index of the second medium. The changes in $n$ can be studied by analyzing the variations in the amplitude or phase of the reflected beam. When developing this kind of sensor, it is necessary to understand under which experimental conditions the detector can measure variations of $n$ with the greatest sensitivity \cite{zhu2017ultrasonic}. From section~\ref{sec:theory}, it can be observed that for angles of incidence close to the critical angle, both the reflected field in amplitude and phase exhibit a strong dependence on the angle of incidence and the refractive index of the second medium, while keeping the optical properties of the first medium constant \cite{dong2016optical}.

%Fig. \ref{fig:alphactheta} illustrates the behavior of the ordinary and extraordinary propagation modes, dividing their reflection behavior into three distinct regions. The yellow line at $45$ degrees can be thought as the $\theta = \alpha$ line. In Region 1, both modes exhibit partial reflection. In Region 2, the ordinary mode transitions into total internal reflection, while the extraordinary mode remains in partial reflection. Finally, in Region 3, both modes are in total internal reflection. The blue line is the ordinary critical angle, that does not depend on $\alpha$ or $\theta$. The red line is the extraordinary critical angle, while the intersection of either the blue or red line with the yellow line corresponds to $\alpha_{Co,Ce} = \alpha$.

\begin{figure}
  \centering
  \includegraphics[width=0.7\linewidth]{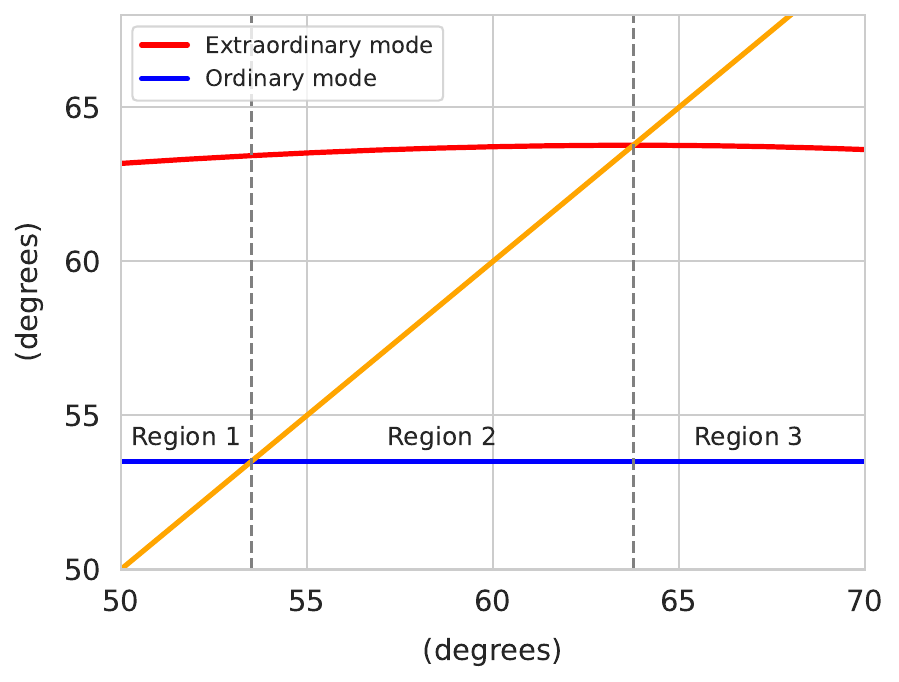}
  \caption{Critical angles $\alpha_{Co}$ and $\alpha_{Ce}$ as functions of $\theta$ for ordinary (blue) and extraordinary (red) modes. The line $\alpha = \theta$ (yellow) determines the boundaries between the three sensitivity regions.}
  \label{fig:alphactheta}
  \end{figure}

Fig. \ref{fig:alphactheta} illustrates the behavior of the ordinary and extraordinary critical angle as a function of $\theta$. For the span of prism angles ($\theta$) considered (between $50$ and $70$ degrees), the extraordinary critical angle $\alpha_{ce}$ (red line) shows slight variations around $63^{\circ}$ whereas $\alpha_{co}$ (blue line) remains constant. The yellow line has unitary slope and shows the angle of incidence since $\theta = \alpha$ and the intersection of either the blue or red line with the yellow line corresponds to $\alpha_{C_{o,e}} = \alpha$. Therefore, for a given value of theta it is clear if the ordinary (extraordinary) mode is in total reflection or not. In Region 1 ($\alpha \lt \alpha_{co} \lt \alpha_{ce}$), both modes exhibit partial reflection . In Region 2 ($\alpha_{co} \lt \alpha \lt \alpha_{ce}$), the ordinary mode transitions into total internal reflection, while the extraordinary mode remains in partial reflection. Finally, in Region 3 ($\alpha_{co} \lt \alpha_{ce} \lt \alpha$), both modes are in total internal reflection.

These distinct regimes highlight the interplay between the refractive index of the surrounding isotropic medium and the critical angles for the modes.

The regions surrounding each intersection with the yellow line (both to the left and right of each crossing) represent areas of maximum sensitivity to small changes in the refractive index of the surrounding medium. This sensitivity arises because, near these intersection points, the reflection properties of each mode change significantly with small variations in the refractive index $n$.

%En la figura 4 se observa que en las condiciones experimentales propuestas, el ángulo crítico real para este sistema cuando $\alpha=\theta$ es un punto estable. Esto nos garantiza que pequeñas imperfecciones en el armado del dispositivo no deberían alterar de manera significativa el desempeño del sensor. Throughout this analysis, we assume the use of a negative uniaxial crystal, where $n_o > n_e$. This assumption is relevant because in negative uniaxial crystals, the critical angle for the ordinary mode is smaller than that for the extraordinary mode, leading to total internal reflection for the ordinary mode occurring at smaller angles of incidence.

%When designing this type of sensor, it is necessary to study how sensitive the geometry is to changes in $\Delta n$. It is important to determine the optimal angle of incidence and polarization to detect small variations in $n$ ($\Delta n$).
\section{Sensitivity analysis}\label{sec:sens}

For a fixed angle of incidence and $n_o$ and $n_e$, the relative change in the detected magnitude is related to the sensitivity $S$ and the change in refractive index $\Delta n$ according to the sensitivity definition proposed by \cite{zhu2017ultrasonic} for this type of sensor:

\begin{equation}
\frac{\Delta I}{I_0} = S \Delta n
\end{equation}

Here, $I_0$ represents the intensity of the incident beam, and $\Delta I$ is the change in the detected intensity. The sensitivity $S$ is evaluated at a constant $n$ and angle of incidence ($\alpha$).

The sensitivity $S$ depends on the type of reflection (partial or total), polarization mode ($s$ or $p$), and the specific experimental setup employed. In the following subsections, the dependence on the parameters $n$, and $\alpha$ is analyzed.

% Fin version 2
\subsection{Partial reflection}\label{sec:partial}

Since $\Delta I$ can be expressed in terms of the variation of the index $n$

\begin{equation}
  \Delta I=I_0 \frac{dr_{o,e}}{dn} \Delta n 
\end{equation}

the sensitivity for each mode in partial reflection is given by
\begin{equation}\label{eq:once}
  S_r^{o,e} = \frac{dr_{o,e}}{dn}  
\end{equation}

\begin{figure}[H]
  \centering
  \includegraphics[width=0.7\linewidth]{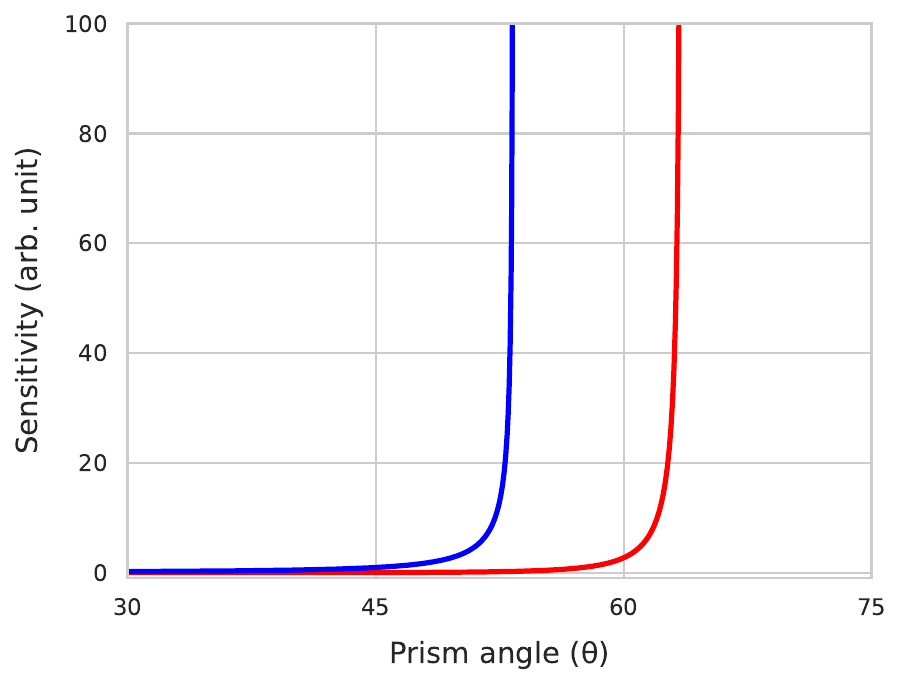}
  \caption{Figure shows the behavior of $S_r^o$ (\textcolor{blue}{\textbf{--}}) and $S_r^e$ (\textcolor{red}{\textbf{--}}) as a function of $\theta$ for calcite.}\label{fig:smodulo}
\end{figure}

Fig. \ref{fig:smodulo} shows the behavior of $S_r^o$ and $S_r^e$ as a function of $\theta$. Note that the sensitivity $S_r$ is monotonically increasing until $\theta$  equals the critical angle (as shown in Fig. \ref{fig:alphactheta} where the yellow line intersects the critical angle lines). For larger values of $\theta$ the sensitivity $S_r^{o,e}$ falls to zero (not shown in Fig.  \ref{fig:smodulo}) since the reflectivity is unitary.

These curves allow us to calculate the $\theta$ angle corresponding to a target sensitivity. The maximum sensitivity tends to infinity when $\theta$ tends to the critical angle. In ordinary case the critical angle is fixed for every $\theta$.  .

\subsection{Total internal reflection}\label{sec:total}
When the angle of incidence is greater than $\alpha_{Co}$ or $\alpha_{Ce}$, the reflected beam experiences a phase shift relative to the incident beam. This phase shift can be measured using interferometric techniques.
In total internal reflection conditions, the incident beam is split into two beams with equal intensity $I_0/2$ and a phase difference $\phi_0$. One beam serves as a reference, while the other impinges on the interface. The interference pattern between the reference and reflected beams is given by:

\begin{equation}
  I = I_0 \cos^2 \left(\frac{\phi_{o,e} + \phi_0}{2}\right)  
\end{equation}

where $\phi_{o,e}$ is the phase difference between the incident and reflected beams for the ordinary and extraordinary modes, respectively. Similar to partial reflection, the dependence of $\Delta I$ on $\Delta n$ can be obtained:

\begin{equation}
\Delta I = -I_0 \sin(\phi_{o,e} + \phi_0) \frac{d\phi_{o,e}}{d\bar{n}} \Delta n
\end{equation}

Interferometers can be adjusted for maximum response when $|\sin(\phi_{o,e} + \phi_0)| = 1$. In this condition, we have:

\begin{equation}
  \Delta I/I_0 = -\frac{d\phi_{o,e}}{d\bar{n}} \Delta n \label{eq:dIphi}
\end{equation}

Therefore, from Eq.~(\ref{eq:dIphi}), the sensitivity for total internal reflection sensors is:

\begin{equation}\label{eq:quince}
  S_{\phi}^{o,e} = -\frac{d\phi_{o,e}}{dn}  
\end{equation}

\begin{figure}[H]
  \centering
  \includegraphics[width=0.7\linewidth]{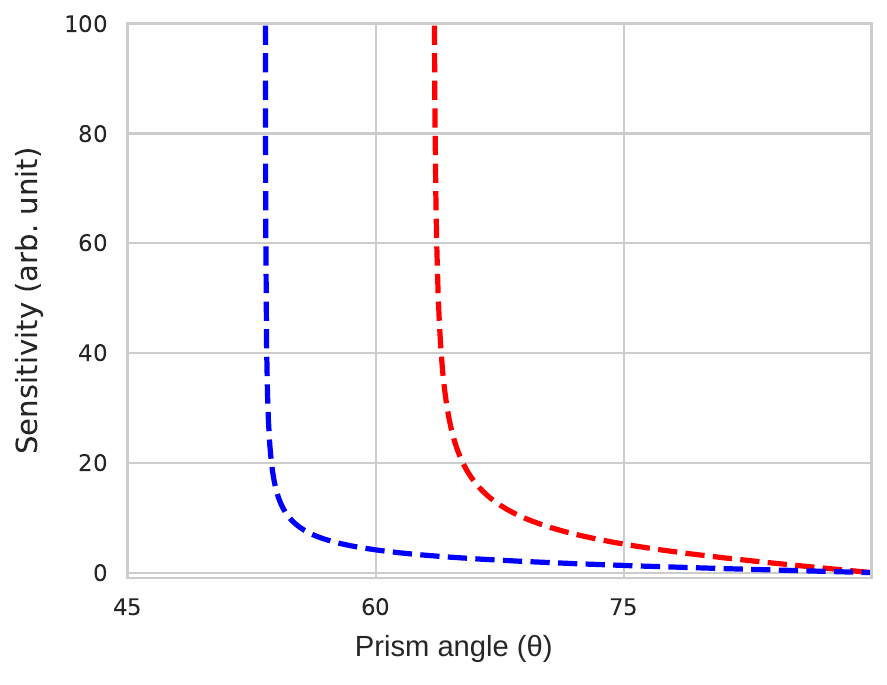}
  \caption{Figure shows the behavior of $S_{\phi}^o$ (\textcolor{blue}{\textbf{-\,-}})and $S_{\phi}^e$ (\textcolor{red}{\textbf{-\,-}}) as a function of $\theta$ for calcite.}
  \label{fig:sphase}
\end{figure}
Analogously to the case of partial reflection, the sensitivity increases as $\theta$ approaches the critical angle. As seen in Fig. \ref{fig:alphactheta} for the extraordinary case, $\alpha_{Co}$ is fixed for all $\theta$, while $\alpha_{Ce}$ varies slightly with $\theta$.

Note that the sensitivity, in both amplitude and phase, tends towards infinity as $\theta$ approaches the critical angle.

\section{Analysis}\label{sec:analysis}

%\subsection{Introducción}

As seen in Fig. \ref{fig:alphactheta}, the existence of two critical angles of total internal reflection divides the system under study into three regions, depending on the angle of the prism $\theta$. In the first region, both ordinary and extraordinary modes are in partial reflection, so the measurement method must be intensity-based. On the other hand, in the third region, both modes are in total internal reflection, and the measurement method must be phase-based. 

Furthermore, in the second region, for this case of a negative crystal, the ordinary mode is in total reflection while the extraordinary mode is in partial reflection, so the measurement method will depend on which mode is chosen for measurement and the region of study. Near the ordinary critical angle, the sensitivity will be greater for the ordinary mode when measured in phase (Fig. \ref{fig:sphase}). Conversely, near the extraordinary critical angle, the sensitivity is greater for the extraordinary mode when measured in intensity (Fig. \ref{fig:smodulo}).

\begin{figure}[H]
   \centering
   \includegraphics[width=0.7\linewidth]{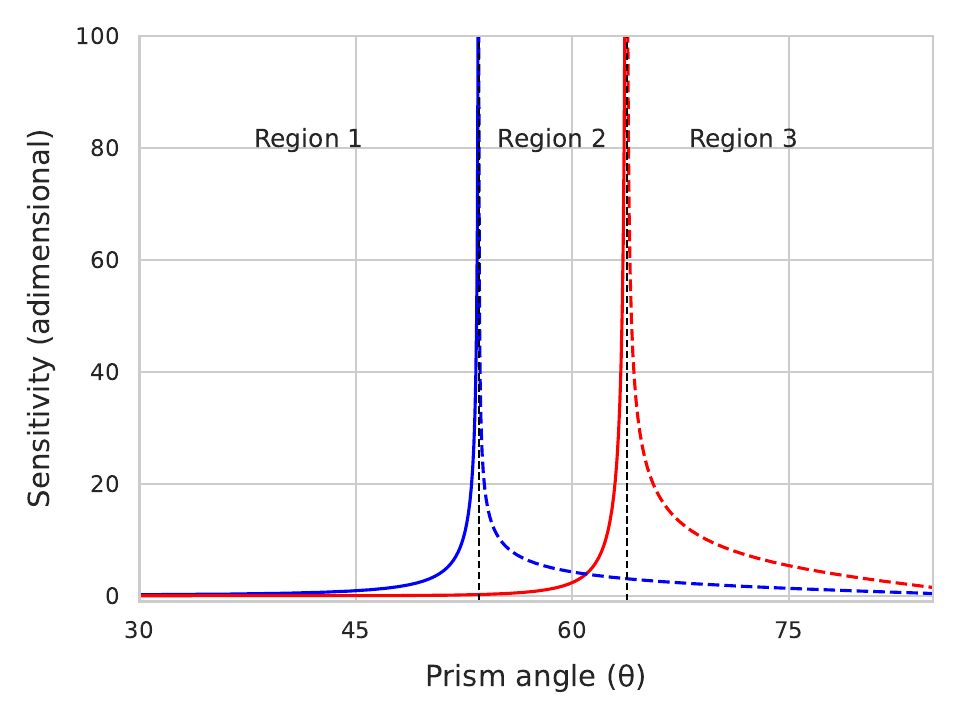}
   \caption{Sensitivity curves for ordinary and extraordinary modes as a function of the angle of incidence $\alpha$. The three labeled regions correspond to different combinations of partial and total reflection, with transitions marked by the critical angles of each mode. 
Solid line represents sensitivity in partial reflection mode and dashed line represents sensitivity in total reflection.
}
   \label{fig:sensitivity}
 \end{figure}

In such systems, it is necessary to reduce the noise accumulated by the measurement beam from the source to the detector. One way to achieve this is by using a reference beam and a sensing beam, measuring the difference in intensity or phase between the two, which results in reduced noise. In the case of the system formed by two isotropic media, if one of the polarization modes is taken as the reference beam and the other as the measurement beam, a very low sensitivity is obtained since both behave similarly around a single critical angle. Therefore, the design approach is to divert a direct reference beam from the output beam. In contrast, in our system where both modes have distinct points of maximum sensitivity, it is possible to take one mode as a reference and the other as a sensing beam, choosing which is considered in each case based on the region of study and the angle of incidence or design. A similar idea, using two channels with different responses to separate the contributions of different parameters and avoid cross-sensitivity, has been proposed for surface plasmon resonance sensors \cite{pang2025theoretical}. The ideal working method in this type of sensor is the differential method, especially in this system where one of the propagation modes can be used as a reference beam while the other is a sensing beam. It is then necessary to analyze the sensitivity of the differential mode in each region. In the following subsections, this sensitivity is calculated for each region and shown in Fig. \ref{fig:sensitivity}.

\subsection{Region 1}

In Region 1, both modes are in partial reflection. Therefore, the differential measurement method will be based on the difference in intensities. According to Eq.~(\ref{eq:once}), the sensitivity will be

 \begin{equation}\label{eq:diesi}
  \Delta I = I_0-I_e=I_0 \frac{\partial r_o}{\partial n} \Delta n - I_0 \frac{\partial r_e}{\partial n} \Delta n = I_0 \left( \frac{\partial r_o}{\partial n} \Delta n - \frac{\partial r_e}{\partial n} \Delta n \right)
 \end{equation}

\begin{equation}
   S_{1} = S_r^o-S_r^e
\end{equation}

Since in our negative crystal, in Region 1 near $\alpha_{Co}$, $S_r^e \approx 0$, it will yield

\begin{equation}
   S_1 \approx S_r^o
\end{equation}

where the extraordinary mode acts as a reference beam, improving noise reduction.
\subsection{Region 2}

In Region 2, we have two working zones. Near $\alpha_{Co}$, we will be interested in measuring in phase using the ordinary mode as the sensing beam, while near $\alpha_{Ce}$, we will use the extraordinary mode as the sensing beam measuring in intensity.

For the first case, an interference experiment can be performed, where the intensity pattern is, if a polarizer is set at an appropriate angle such that the detected intensity is that of the incident beam times the reflectivity of each mode

\begin{equation}\label{eq:diesinueve}
   I/I_0=r_{o}^2+r_{e}^{2}+2r_{o}r_{e}\cos^2\left(\phi_{e}-\phi_{o}\right)
 \end{equation}

 In this zone, $r_o=1$ and $\phi_e=0$. The maximum response will occur for $\phi_o - \phi_e= \pi$, and can be adjusted by means of a rotating waveplate in front of the incident beam. Therefore

\begin{equation}
   \Delta I/I_0 = 2 r_{e} \left(\frac{\partial r_{e}}{\partial n}-\frac{\partial\phi_{o}}{\partial n}\right) \Delta n
 \end{equation}

Since $\frac{\partial r_e}{\partial n} \ll \frac{\partial \phi_o}{\partial n}$, it follows
 \begin{equation}
   S_2^A \approx -2 r_e \frac{\partial\phi_{o}}{\partial n}
 \end{equation}

which is proportional to the sensitivity of the ordinary mode $S_{\phi}^o $ (Eq. \ref{eq:quince}) but with a significant reduction in noise due to using the extraordinary beam as reference.

 On the other hand,  near $\alpha_{Ce}$  we operate measuring intensities (Eq. \ref{eq:diesi})

 \begin{equation}
     \Delta I = I_0 \frac{\partial r_o}{\partial n} \Delta n  - \frac{\partial r_e}{\partial n} \Delta n
 \end{equation}
 since $r_o = 1$, the sensitivity is
 \begin{equation}
   S_2^B = \frac{dr_e}{dn}
 \end{equation}

which is the same as the extraordinary mode seen in Eq. \ref{eq:once}) but with a significant reduction in noise due to using the ordinary beam as reference.

 \subsection{Region 3}

 In Region 3, both ordinary and extraordinary modes are in total internal reflection, which implies $r_o = r_e = 1$. Therefore, the differential measurement method is based on the difference in phase. According to Eq. \ref{eq:diesinueve}, the sensitivity is

 \begin{equation}
   S_3 = 2\left(\frac{\partial\phi_{e}}{\partial n}-\frac{\partial\phi_{o}}{\partial n}\right) 
 \end{equation}

 Since $\frac{\partial\phi_{o}}{\partial n} \approx 0$, the sensitivity will be approximately equal to $S_{\phi}^e$
 
 \begin{table}[htbp] % Placement options: h=here, t=top, b=bottom, p=page
  \centering % Centers the table horizontally
  \begin{tabular}{|l|l|l|l|}
    \hline
    $S_r^o$         & $S_{\phi}^o$    & $S_r^e$        & $S_{\phi}^e$    \\ \hline
    $0.043^{\circ}$ & $0.018^{\circ}$ & $0.130^{\circ}$ & $0.085^{\circ}$ \\ \hline
    \end{tabular}
    \caption{Angular distance (in degrees) from the critical angle for total internal reflection required to achieve a sensitivity of approximately $100\Delta n$ for each polarization mode (ordinary and extraordinary), under both partial and total reflection conditions.}
          \label{tab:sensitivity_distance} % Label for cross-referencing
\end{table}

In an experimental setup, the intensity is the value to be measured in partial reflection. On the other hand, the phase is the measured magnitude in total reflection by interferometric methods. If these magnitudes are detected with a relative uncertainty of 1/1000 and the variations of $\bar{n}$ are of the order $1/100000$, then the setup requires a minimum sensitivity of $100$.
Table \ref{tab:sensitivity_distance} shows the angular distance to the total reflection critical angle for each mode, to get a sensitivity of an order of $S\approx 100 \Delta n$. For both ordinary and extraordinary modes, it can be seen that it is possible to get farther from the critical angle in partial reflection than in total reflection. On the other hand, extraordinary mode allows one to get farther from the critical angle than the ordinary mode. This is because in a negative crystal the extraordinary index of refraction is closer to the index of refraction of the dielectric medium.

This result is consistent with the findings in \cite{caro2023analytical}, which also show not only similar conclusions, but also similar values compared to the extraordinary mode because of the selection of a index of refraction similar to $n_e$ in calcite.
At the moment of design of this type of sensors, it is imperative to choose a material appropriate to the application. As seen, having either a ordinary or extraordinary index of refraction close to the index of refraction of the dielectric medium is a good choice to maximize the sensitivity of that mode. While the available uniaxial materials are limited compared to isotropic media, this configuration has the advantage of not needing a reference beam to measure in differential mode.

\section{Conclusions}

This study explores the sensitivity of an optical refractive index sensor that utilizes an interface between a uniaxial crystal and an isotropic medium. Our findings provide significant insights into sensor performance under the proposed design parameters. We found that sensitivity is maximized at angles of incidence close to the critical angle of total internal reflection, a trend consistent on both partial and total reflection modes. This observation aligns with previous numerical and experimental studies for isotropic media. Furthermore, we determined that the extraordinary mode exhibits higher sensitivity than the ordinary mode for both types of reflection.

The use of uniaxial crystals, such as calcite, offers an advantage over isotropic interfaces by enabling a differential sensing method. This technique leverages the distinct critical angle for ordinary and extraordinary modes. By using one polarization mode as a reference and the other as a sensing beam, the system maintain a high sensitivity while having a reduction in common noise sources compared to single-mode detection. This inherent capability to utilize an internal reference beam eliminates the need for an external reference system, a common limitation in conventional isotropic sensor designs. The selection of a uniaxial material with either an ordinary or extraordinary refractive index close to that of the surrounding dielectric medium is crucial for maximizing the sensitivity of that specific mode, highlighting the importance of careful material selection during the design phase.

While integrating uniaxial crystals may introduce additional complexity and cost into the sensor design, the potential benefits in terms of sensitivity and accuracy make them a promising alternative for demanding applications like biomedical diagnostics and environmental monitoring.

This work establishes a theoretical and analytical framework for developing highly sensitive and versatile optical sensors based on uniaxial-isotropic interfaces. The analytical expressions for reflection coefficients and critical angles, along with the sensitivity maps presented, provide valuable tools for optimizing practical configurations. Future studies should focus on the practical integration of these sensors into real-world applications, addressing challenges such as cost reduction and alignment stability to enhance their feasibility for widespread use.

\bigskip

% \appendix
% \section{Ángulo crícito}
% La continuidad de fase entre el campo eléctrico incidente y transmitido en una interfaz da como lugar a
% \begin{equation}
%   \frac{1}{u''_i}\vec{N}_e \cdot \hat{t} = \frac{1}{u}\vec{S}^t \cdot \hat{t}
% \end{equation}
% donde $u''_i$ es la velocidad de propagación de la onda incidence extraordinaria, $\vec{N}_e$ la normal al frente de onda de la onda extraordinaria, $u$ la velocidad de fase en el medio isótropo y $\vec{S}^t$ la dirección del haz transmitido.

% Esta relación puede escribirse en términos del ángulo transmitido $\beta_e^T$ y el ángulo incidente $\alpha$
% \begin{equation}\label{eq:betaet}
%   \sin\beta_e^T=\frac{n_{o}n_{e}\sqrt{h_{x}}\sin\alpha}{n_{w}\sqrt{n_{o}^{2}n_{e}^{2}\sin^{2}\alpha+\big(h_{x}\cos\alpha+h_{xz}\sin\alpha\big)^{2}}}
% \end{equation}
% \begin{equation}
%   h_{x}=n_{o}^{2}z_{3z}^{2}+n_{e}^{2}z_{3x}^{2}
% \end{equation}
% \begin{equation}
%   h_{xz}=(n_{e}^{2}-n_{o}^{2})z_{3z}z_{3x}
% \end{equation}
% En el caso de reflexión total interna, el ángulo de transmisión es igual a $\beta_e^T=90^\circ$, llegando a
% \begin{equation}
%   n_{w}^{2}\bigg(n_{o}^{2}n_{e}^{2}\sin^{2}\alpha+\big(h_{x}\cos\alpha_{c}+h_{xz}\sin\alpha_{c}\big)^{2}\bigg)=n_{o}^{2}n_{e}^{2}h_{x}\sin^{2}\alpha_{c}
% \end{equation}
% Esta ecuación puede resolverse de manera exacta
% \begin{equation}
%   \tan\frac{\alpha_C}{2}=\sqrt{1+\frac{\left(h_{xz}n-n_{e}n_{o}\sqrt{h_{x}-n^{2}}\right)^{2}}{h_{x}^{2}n^{2}}}+\frac{h_{xz}}{h_{x}}-\frac{n_{e}n_{o}\sqrt{h_{x}-n^{2}}}{h_{x}n}
% \end{equation}

\section{Appendix: Angle of Total Reflection }

In this appendix, we derive the expression for the critical angle $\alpha_{Ce}$ of total internal reflection for the extraordinary mode, under the geometry where the optical axis lies within the plane of incidence.

This result is obtained from the dispersion relation of the extraordinary wave in a uniaxial crystal, as described in \cite{perez2005isotropic}. There, the reflection coefficients were deduced in terms of the wavevector components. Here, we rewrite them in terms of the angles of incidence $\alpha_e$ and transmission $\beta_e$ to simplify their physical interpretation and facilitate numerical analysis.

%The phase continuity between the incident and transmitted electric field at an interface leads to the following condition:

%\begin{equation}
%  \frac{1}{u''_i}\vec{N}_e \cdot \hat{t} = \frac{1}{u}\vec{S}^t \cdot \hat{t}
%\end{equation}

%here $u''_i$ is the propagation velocity of the extraordinary incident wave, $\vec{N}_e$ is the normal to the wavefront of the extraordinary wave, $u$ is the phase velocity in the isotropic medium, and $\vec{S}^t$ is the direction of the transmitted beam.

%This relation arises from the continuity of the tangential component of the wave vector at the interface, which implies that the tangential wave number must be the same in both media. Considering propagation in a uniaxial crystal with its optical axis lying in the plane of incidence, geometric analysis and the dispersion relation lead to the following equation for the transmitted angle:

\begin{equation}\label{eq:betaet}
  \sin\beta_e=\frac{n_{o}n_{e}\sqrt{h_{x}}\sin\alpha_e}{n\sqrt{n_{o}^{2}n_{e}^{2}\sin^{2}\alpha_e+\big(h_{x}\cos\alpha_e+h_{xz}\sin\alpha_e\big)^{2}}}
\end{equation}
where $n_o$ and $n_e$ are the ordinary and extraordinary refractive indices of the uniaxial crystal, $n$ is the refractive index of the isotropic medium, and $\alpha_e$ is the angle of incidence, with the following auxiliary parameters defined in \cite{simon2007waves}

\begin{equation}
  h_{x}=n_{o}^{2}\left(\hat{z}_{3}.\hat{z}\right)^{2}+n_{e}^{2}\left(\hat{z}_{3}.\hat{x}\right)^{2}
\end{equation}

\begin{equation}
  h_{xz}=(n_{e}^{2}-n_{o}^{2})\left(\hat{z}_{3}.\hat{z}\right)\left(\hat{z}_{3}.\hat{x}\right)
\end{equation}

where $\hat{z}_{3}.\hat{x}$ and $\hat{z}_{3}.\hat{z}$ are the unit vectors in the $x$ and $z$ directions of the optical axis $\hat{z}_{3}$, respectively.
In the case of total internal reflection, the transmission angle is equal to $\beta=90^\circ$, meaning that the transmitted beam becomes an evanescent field within the second medium. From this condition, the equation for the critical angle is obtained:

\begin{equation}
  n^{2}\bigg(n_{o}^{2}n_{e}^{2}\sin^{2}\alpha+\big(h_{x}\cos\alpha_{c}+h_{xz}\sin\alpha_{c}\big)^{2}\bigg)=n_{o}^{2}n_{e}^{2}h_{x}\sin^{2}\alpha_{Ce}
\end{equation}

Solving for $\alpha_{Ce}$ yields:

\begin{equation}
\cot{\alpha_{Ce}}=\frac{n_{o}n_{e}\sqrt{h_{x}-n^2}-n h_{xz}}{n h_{x}}
\end{equation}

This expression shows that the extraordinary critical angle in a uniaxial crystal depends not only on the refractive indices of the incident and transmitted media but also on the orientation of the optical axis within the plane of incidence. 
% Bibliography

\ack{The author thanks CONICET for the doctoral fellowship granted to G.~E.~Caro.}

\funding{This work was supported by the research grants UBACYT2020-20020190100032BA, UBACYT2020-20020190100275BA and PICT2020-03741.}

\data{No new data were created or analysed in this study. All results can be reproduced from the analytical expressions given in the article.}

\bibliographystyle{iopart-num}
\bibliography{refs}

\providecommand{\newblock}{}
\begin{thebibliography}{10}
\expandafter\ifx\csname url\endcsname\relax
  \def\url#1{{\tt #1}}\fi
\expandafter\ifx\csname urlprefix\endcsname\relax\def\urlprefix{URL }\fi
\providecommand{\eprint}[2][]{\url{#2}}

\bibitem{das2023surface}
Das S, Devireddy R and Gartia M~R 2023 {\em Biosensors\/} {\bf 13} 396

\bibitem{zhu2017ultrasonic}
Zhu X, Huang Z, Wang G, Li W, Zou D and Li C 2017 {\em Optics letters\/} {\bf
  42} 439--441

\bibitem{chen2018situ}
Chen J, Guo W, Xia M, Li W and Yang K 2018 {\em Optics express\/} {\bf 26}
  25510--25523

\bibitem{vallejo2021dielectric}
Vallejo E~C, Romano C~C, Veiras F and Brazzano L~C 2021 Dielectric optical
  interfaces in total internal reflection for ultrasound detection {\em 2021
  IEEE UFFC Latin America Ultrasonics Symposium (LAUS)\/} (IEEE) pp 1--4

\bibitem{dong2016optical}
Dong B, Sun C and Zhang H~F 2016 {\em IEEE Transactions on Biomedical
  Engineering\/} {\bf 64} 4--15

\bibitem{araguillin2025detailed}
Araguillin-L{\'o}pez R~D, M{\'e}ndez-Cevallos A~D and Costa-Vera C 2025 {\em
  Sensors\/} {\bf 25} 894

\bibitem{chaudhary2025optically}
Chaudhary K, Illienko M, van~den Hooven T, Witte S and Planken P 2025 {\em
  Optics Express\/} {\bf 33} 199--214

\bibitem{sharma2024compact}
Sharma V~K 2024 {\em Journal of Optics\/} {\bf 26} 045802

\bibitem{zhang2017optofluidic}
Zhang L, Zhang Z, Wang Y, Ye M, Fang W and Tong L 2017 {\em Photonic Sensors\/}
  {\bf 7} 97--104

\bibitem{zhou2018dynamic}
Zhou Y, Zou H, Zhong L, Li J, Li B, Tian J and Lu X 2018 {\em Scientific
  Reports\/} {\bf 8} 15231

\bibitem{efimov2024determination}
Efimov I~M, Vanyushkin N~A and Gevorgyan A~H 2024 {\em Photonics\/} {\bf 11} 56

\bibitem{lekner2016theory}
Lekner J 2016 {\em Springer Series on Atomic, Optical, and Plasma Physics\/}
  {\bf 87}

\bibitem{caro2021influence}
Caro G~E, Veiras F~E, Acosta E~O and Perez L~I 2021 {\em Applied Optics\/} {\bf
  60} 4573--4581

\bibitem{simon2007waves}
Simon M~C and Gottschalk K~V 2007 {\em Optik\/} {\bf 118} 457--470

\bibitem{pang2025theoretical}
Pang C, Xu H, Gan X, Feng Y and Jiang S 2025 {\em Journal of Optics\/} {\bf 27}
  045005

\bibitem{caro2023analytical}
Caro G~E, Acosta E~O, Veiras F~E and Perez L~I 2023 {\em Optik\/} {\bf 295}
  171534

\bibitem{perez2005isotropic}
Perez L~I, Garea M~T and Echarri R~M 2005 {\em Optics communications\/} {\bf
  254} 10--18

\end{thebibliography}

\end{document}